\documentclass[preprint,12pt]{elsarticle}

\usepackage{xcolor}
\usepackage{multirow}
\usepackage{amsmath}
\usepackage{siunitx}
\usepackage{eurosym}
\usepackage{nameref}
\usepackage{fullpage}
\usepackage{natbib}
\usepackage{xurl}
\usepackage{float}
\usepackage{framed}
\usepackage[colorlinks=true, linkcolor=blue, citecolor=blue, urlcolor=blue]{hyperref}
\usepackage[capitalize]{cleveref}
\usepackage{threeparttable}
\usepackage[version=4]{mhchem}
\allowdisplaybreaks
\usepackage{amssymb}
\usepackage{tikz}
\usetikzlibrary{positioning,arrows.meta}

\journal{Energy}

\begin{document}
	
	\begin{frontmatter}
		
		\title{Energy storage sizing under uncertainty for decarbonizing off-grid Arctic energy systems}
		
		\author[SI]{Saket Adhau\corref{cor1}}
		\ead{saket.adhau@sintef.no}
		\cortext[cor1]{Corresponding author}
		
		\affiliation[SI]{organization={SINTEF Industry},
			addressline={Richard Birkelands vei 3}, 
			city={Trondheim},
			postcode={7034}, 
			country={Norway}}
		
		\affiliation[ser]{organization={SINTEF Energy Research},
			addressline={Sem S{\ae}lands vei 11}, 
			city={Trondheim},
			postcode={7034}, 
			country={Norway}}
		
		\author[SI]{Lars Hellemo}
		\author[ser]{Davide Tommasini}
		\author[ser]{Sigrid Aunsmo}
		\author[SI]{Benjamin B{\o}e Synnev{\aa}g}
		\author[SI]{Mari Juel}
		\author[ser]{Brage Rugstad Knudsen}
		
		\begin{abstract}
			
				Phase-in of varying renewable energy sources in remote Arctic settlements requires energy storage or fossil generators to balance supply and demand. Battery and thermal energy storage (TES), coupled through an electric boiler, can displace diesel for both electricity and heat, but the best mix depends on how weather and demand vary between years. We size both stores with a two-stage stochastic program: capacities are chosen once, and hourly operation is optimized for each weather year under an annual CO$_2$ cap. The model is applied to Isfjord Radio, an off-grid site on Svalbard with PV, a diesel generator with heat recovery and planned wind turbines, using eleven weather years (2015--2025). We size storage for each year separately and then operate every design in all eleven years. At the base cap (87.6~t~CO$_2$/yr), storage mainly saves fuel: the single-year designs differ by up to 50\% in TES capacity but by at most 0.2\% in total cost, and all meet the cap in every year. When the cap is tightened by 5--10\%, the most demanding year sets the design, the battery grows to 221--399~kWh and the TES to 1046--2000~kWh, and eight to ten of the eleven single-year designs cannot meet the cap in at least one other year. Below about 90\% of the base cap, storage alone is not enough. The results favour sizing on all available weather years and a well-insulated TES, which covers the extra storage of a tighter cap far more cheaply than a battery. 
		
		\end{abstract}
		
		
	\end{frontmatter}
	
	\section*{Nomenclature}\label{sec:nomenclature}
	\begin{tabular}{@{}lp{0.78\linewidth}@{}}
		\multicolumn{2}{@{}l@{}}{\textit{Sets and indices}} \\
		$\mathcal{T}$, $t$ & Hourly time steps, $|\mathcal{T}| = 8760$ \\
		$\mathcal{S}$, $s$ & Weather-year scenarios, $|\mathcal{S}| = N_s$ \\
		$n$ & Node (PV, WT, DG, EB, battery, TES) \\[0.3em]
		\multicolumn{2}{@{}l@{}}{\textit{Parameters}} \\
		$\pi_s$ & Probability of scenario $s$ \\
		$r$, $H$ & Discount rate, investment horizon \\
		$L_n$, $\gamma_n$, $\beta_n$ & Lifetime, capital-cost factor and residual lifetime fraction of asset $n$ \\
		$\bar{\delta}$ & Average discount factor for operating cost \\
		$c_n$, $c_\text{diesel}$ & Storage capex (\euro/kWh), diesel price (\euro/L) \\
		$\phi_\text{diesel}$, $\text{LHV}_\text{diesel}$ & Diesel CO$_2$ factor (kg/L), lower heating value (kWh/L) \\
		$\bar{P}_n$, $\bar{E}_n^0$ & Rated power (kW), pre-existing storage capacity (kWh) \\
		$\rho_{n,t,s}$ & Renewable availability profile, $\in [0, 1]$ \\
		$\eta_n^{\text{ch}}, \eta_n^{\text{dis}}$, $\lambda_n$ & Charge and discharge efficiency, hourly loss rate of storage $n$ \\
		$\eta_\text{DG,el}$, $\eta_\text{DG,heat}$ & DG electrical efficiency, recovered heat per unit electricity \\
		$\eta_\text{EB}$ & Electric-boiler efficiency \\
		$D_{t,s}^\text{el}, D_{t,s}^\text{th}$ & Electrical and thermal demand (kW) \\
		$M$, $\overline{\text{CO}_2}$ & Deficit penalty (\euro/kWh), annual CO$_2$ cap \\[0.3em]
		\multicolumn{2}{@{}l@{}}{\textit{Variables}} \\
		$\bar{E}_n^{\text{inv}}$ & Invested storage capacity (first stage, kWh) \\
		$f_{n,t,s}$ & Power or heat flow of node $n$ (kW) \\
		$e_{n,t,s}$, $p_{n,t,s}^{\text{ch}}, p_{n,t,s}^{\text{dis}}$ & Stored energy (kWh), charge and discharge power (kW) \\
		$\delta_{t,s}^\text{el}, \delta_{t,s}^\text{th}$, $q_{\text{waste},t,s}$ & Demand deficits, discarded heat (kW) \\[0.3em]
		\multicolumn{2}{@{}l@{}}{\textit{Abbreviations}} \\
		\multicolumn{2}{@{}p{0.98\linewidth}@{}}{DG diesel generator; EB electric boiler; LP linear program; PV photovoltaic; TES thermal energy storage; WT wind turbine} \\
	\end{tabular}
	\vspace{0.5em}
	
	\section{Introduction}\label{sec:introduction}
	
	Most off-grid settlements in the Arctic generate electricity from diesel generators, using heat recovered from the generators for space heating \cite{holdmann2019renewable,das2019renewable}. Wind and solar power can replace much of the diesel used for electricity. But every hour in which the generator is off is also an hour without recovered heat, requiring other sources to cover the heat demand. This direct link between electricity and heat is one of the main obstacles for phasing out fossil fuels in Arctic settlements \cite{energiplan2023}.

	Energy storage can help with both. Batteries can store surplus wind and solar power and supply electricity or heat through an electric boiler. Thermal energy storage (TES), primarily by means of hot-water tanks, can only return heat but costs about a tenth as much per kWh as batteries \cite{dea_storage}. How much of each to build depends on their costs, on the installed wind and solar capacity, and on how wind, sun and demand vary from hour to hour and from year to year. In the Arctic, these variations are large: there is no sun for months in winter, and wind and demand differ significantly between years.

	Hybrid diesel systems with wind, solar and heat recovery have been described for Alaska \cite{holdmann2019renewable} and northern Canada \cite{das2019renewable}, and Temiz and Dincer \cite{temiz2022unique} analysed a system with thermal storage for Arctic communities. Such systems are usually sized with tools such as HOMER \cite{homer2022} or with optimization models \cite{lu2020review,arefifar2015review}, mostly for one representative year and for electricity only \cite{fathima2015optimization}. Studies of larger power systems show that one year can be misleading: a system designed for one weather year can perform poorly in another \cite{pfenninger2017dealing,zeyringer2018designing}, storage needs are set by rare long calm periods and by differences between years \cite{ruhnau2022storage}. At the same time, studies have shown that shortening the time series used for sizing can distort the storage size \cite{kotzur2018impact}. A common way to use several weather years is two-stage stochastic programming \cite{conejo2010decision,birge2011introduction,ringkjob2018review}. Here, the storage size is chosen once and the hourly operation is then optimized for each year separately. This method has been used for multi-energy systems in, among others, buildings and districts \cite{mavromatidis2018design}, and the conversion of electricity to heat has mostly been studied as a source of flexibility for grid-connected district heating \cite{bloess2018review}. To the best of our knowledge, a gap in the literature remains on the sizing of battery and thermal storage together over many weather years for an off-grid system in which the diesel generator links electricity and heat, and in which electricity can be turned into heat but not the reverse.

	In this paper, we size battery and thermal storage for Isfjord Radio, an off-grid site on Svalbard ($78^\circ$N) with 298~kWp of PV, diesel generators with heat recovery, electric boilers, and 80~kW of planned wind turbines. We use eleven years of hourly data (2015--2025) and require the annual CO$_2$ emissions to stay below a cap in every year. Using these data, we size the storage for each year on its own, test every design in all eleven years, and compare it with one design sized on all years together. The paper makes three contributions:
	\begin{enumerate}
		\item It tests whether storage sized on one weather year still works in other years, for an off-grid system in which the diesel generator links electricity and heat.
		\item By tightening the emission cap step by step, it identifies when sizing on a single year stops being enough, and it tests whether a design sized on all years holds in a year it has not seen.
		\item It shows how much storage depends on the installed wind capacity and on the hourly timing of the wind input, which can differ strongly between resource assessments, reanalysis data and measurements.
	\end{enumerate}
	We organize the remainder of the paper as follows: \Cref{sec:methodology} presents the system, the model and the input data, \Cref{sec:results} the results, \Cref{sec:discussion} the discussion, and \Cref{sec:conclusion} the conclusions.
	
	\section{Methodology}\label{sec:methodology}
	
\begin{figure}[H]
		\centering
		\begin{tikzpicture}[
			box/.style={draw, rounded corners, align=left, text width=3.25cm, inner sep=5pt, font=\footnotesize},
			head/.style={font=\footnotesize\bfseries, align=center},
			arr/.style={-{Stealth[length=2.5mm]}, thick}]
			\node[box] (in) {Metered site data (PV 2025; electricity and heat 2021--2025)\\[3pt] MET Norway station wind (2015--2025)\\[3pt] Wind-resource assessment (turbine output)\\[3pt] NASA POWER reanalysis\\[3pt] Techno-economic parameters};
			\node[box, right=0.55cm of in] (prep) {Cleaning and gap filling\\[3pt] Gradient-boosted regression for unmetered years\\[3pt] Quantile mapping of station wind onto turbine output\\[3pt] Demand at the 2024 level\\[3pt] $\Rightarrow$ 11 hourly weather-year scenarios};
			\node[box, right=0.55cm of prep] (model) {Two-stage stochastic LP (EnergyModelsX)\\[3pt] 1st stage: battery and TES capacity\\[3pt] 2nd stage: hourly dispatch per scenario\\[3pt] Per-scenario CO$_2$ cap, deficit penalty\\[3pt] Min.\ discounted capex + expected fuel cost};
			\node[box, right=0.55cm of model] (out) {Single-year vs.\ stochastic designs\\[3pt] Expanding scenario sets\\[3pt] Out-of-sample and cross-year tests\\[3pt] CO$_2$-cap sweep\\[3pt] Wind-capacity sweep\\[3pt] Cost and demand sensitivity};
			\node[head, above=3pt of in] {Input data};
			\node[head, above=3pt of prep] {Data preparation};
			\node[head, above=3pt of model] {Optimization model};
			\node[head, above=3pt of out] {Analyses};
			\draw[arr] (in) -- (prep);
			\draw[arr] (prep) -- (model);
			\draw[arr] (model) -- (out);
		\end{tikzpicture}
		\caption{Overview of the workflow: input data, data preparation (\Cref{sec:data_prep}), the two-stage stochastic sizing model (\Cref{sec:methodology}) and the analyses (\Cref{sec:results}).}
		\label{fig:framework}
	\end{figure}
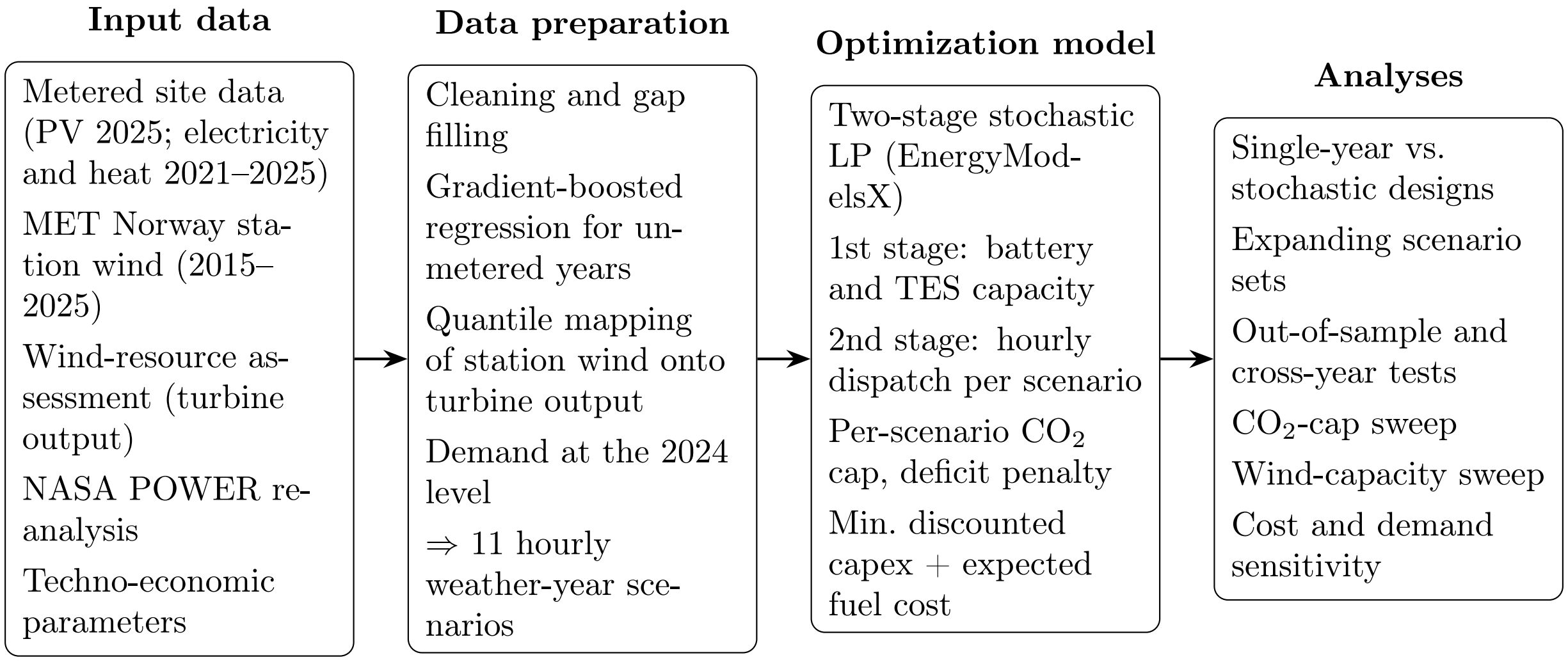

	This section describes the site, the optimization model and the input data. \Cref{fig:framework} gives an overview of the workflow.
	
	\subsection{System description}\label{sec:system_description}
	
	Isfjord Radio is a former coastal radio station at Kapp Linn\'e ($78.06^\circ$N, $13.63^\circ$E) on Spitsbergen, Svalbard. It has no grid connection and lies about 800~km from the Norwegian mainland. In winter, buildings become uninhabitable within hours if the heating fails \cite{energiplan2023}. The site is run as a small hotel and research base; it is staffed during the tourist season and mostly empty otherwise. The site also still hosts activities for Telenor, the Norwegian Coastal Administration (Kystverket), Avinor and others, so it needs a reliable energy supply all year, also when the hotel is closed.

	The site has been supplied by diesel generators whose waste heat is recovered for heating. A 298~kWp PV array (on roofs and on the ground) and two 62~kW electric boilers are now installed. No wind turbines are installed today. A wind-resource assessment for the site considers three small turbines with 80~kW in total, and these form the base case. Wind and sun complement each other over the year: PV produces nothing during the polar night and around the clock near midsummer, while wind is strongest in winter. A bird-breeding restriction may limit turbine operation in summer. It is not part of the base case; \Cref{sec:sensitivity} tests a stop from May to August.

\begin{figure}[H]
		\centering
		\includegraphics[scale=0.5]{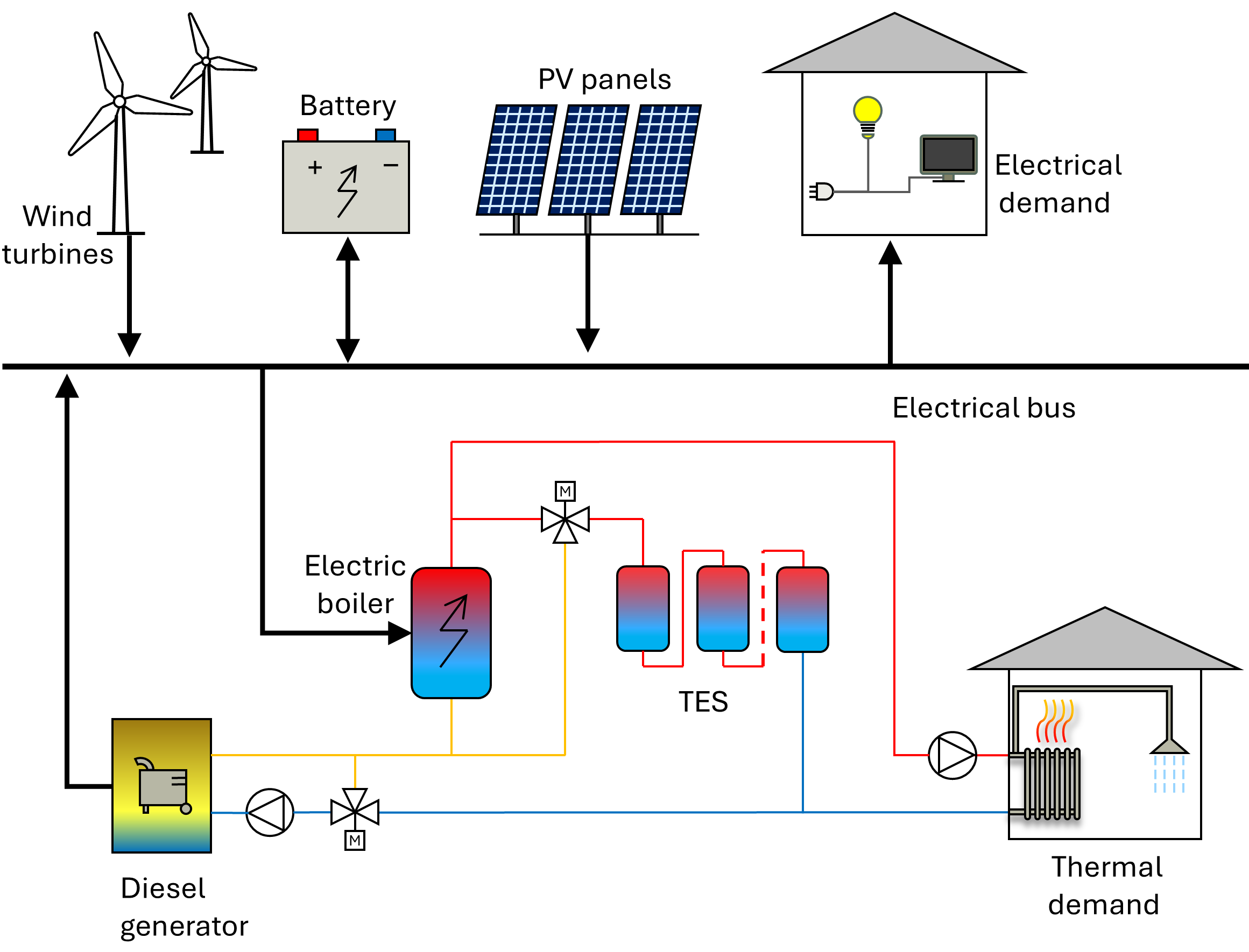}
	\caption{Simplified heat and power topology of Isfjord Radio.}
		\label{fig:system_schematic}
	\end{figure}

	The model (\Cref{fig:system_schematic}) has the following components:
	\begin{itemize}
		\item \textbf{Diesel generator (DG)}: 200~kW. It turns 25\% of the fuel energy into electricity ($\eta_\text{DG,el} = 0.25$) and delivers 0.42~kWh of recovered heat per kWh of electricity ($\eta_\text{DG,heat} = 0.42$), that is, about 10\% of the fuel energy.
		\item \textbf{PV and wind turbines (WT)}: 298~kWp of PV and 80~kW of rated wind power. Their output follows the weather and can be reduced (curtailed) but not increased.
		\item \textbf{Electric boiler (EB)}: 124~kW. It turns electricity into heat and is the only link from the electrical to the thermal side.
		\item \textbf{Battery}: lithium-ion, with a maximum charge and discharge power of 180~kW, and charge and discharge efficiencies of 0.98 and 0.97 \cite{dea_storage}. The model chooses the energy capacity between 0 and 1000~kWh.
		\item \textbf{Thermal energy storage (TES)}: hot-water tank, with a maximum charge and discharge power of 180~kW. The model chooses the energy capacity between 0 and 2000~kWh. The tank loses 0.5\% of its stored heat per hour, so 11\% is lost after a day. A well-insulated tank of this size would lose about 0.1\% per hour (Supplementary Material, Note~S1); the higher value allows for pipes, connections and an outdoor installation. \Cref{sec:sensitivity} varies the loss between 0.1 and 2\% per hour.
	\end{itemize}
	Electricity from PV, wind and the generator serves the electrical demand, charges the battery and runs the boiler. Heat from the generator and the boiler serves the heat demand and charges the TES; surplus heat is released to the surroundings. The battery can therefore serve both electricity and heat demand, while the TES can only serve heat demand.

	\subsection{Optimization formulation}
	
	The model chooses the battery and TES sizes that give the lowest total cost over $H = 20$~years: the investment in storage plus the cost of the diesel burned. It does so in two stages. In the first stage, it chooses the storage capacities $\bar{E}_n^{\text{inv}}$, which must be the same for all weather years $s$ (the scenarios). In the second stage, it decides for every hour $t$ of every weather year how the system is operated: the energy flows $f_{n,t,s}$, the energy stored $e_{n,t,s}$, the charging and discharging power $p^{\text{ch}}_{n,t,s}, p^{\text{dis}}_{n,t,s}$, and any unserved demand $\delta_{t,s}$. Each time step is $\Delta t = 1$~h. The objective is the net present cost:
	\begin{equation}\label{eq:objective}
		\min_{\bar{E}_\text{bat}^{\text{inv}}, \bar{E}_\text{tes}^{\text{inv}}} \quad \sum_{n \in \{\text{bat}, \text{tes}\}} \gamma_n \, c_n \, \bar{E}_n^{\text{inv}} \; + \; H \bar{\delta} \sum_{s \in \mathcal{S}} \pi_s \, C_{\text{op},s}
	\end{equation}
	The first term is the storage investment and the second the average annual operating cost over the scenarios, discounted over the horizon. The factor $\gamma_n$ adds the cost of replacing an asset that lasts less than $H$ and subtracts the value left at the end, assuming linear depreciation \cite{energymodelsbase}:
	\begin{equation}\label{eq:capex_factor}
		\gamma_n = \sum_{k=0}^{N_n - 1} (1+r)^{-k L_n} - \beta_n (1+r)^{-H}, \qquad N_n = \left\lceil H/L_n \right\rceil, \quad \beta_n = (N_n L_n - H)/L_n,
	\end{equation}
	where $r$ is the discount rate. For $r = 7\%$, this gives $\gamma_\text{bat} = 1.190$ (the battery is replaced once) and $\gamma_\text{tes} = 0.914$. The operating cost $C_{\text{op},s}$ is paid every year and is discounted with the average factor
	\begin{equation}\label{eq:discount}
		\bar{\delta} = \frac{1 - (1+r)^{-H}}{H \ln(1+r)},
	\end{equation}
	so that $H \bar{\delta} \approx 11.0$: one euro saved every year for 20~years is worth about 11 euros today. The operating cost is the fuel cost plus a penalty on unserved demand:
	\begin{equation}\label{eq:cop}
		C_{\text{op},s} = c_\text{diesel} \sum_{t \in \mathcal{T}} \frac{f_{\text{DG,fuel},t,s} \, \Delta t}{\text{LHV}_\text{diesel}} \; + \; M \sum_{t \in \mathcal{T}} \!\left(\delta_{t,s}^\text{el} + \delta_{t,s}^\text{th}\right) \Delta t
	\end{equation}
	Storage maintenance and battery ageing are not modelled, and the replacement battery costs the same as the first.

	\paragraph{Constraints} In every hour, supply must equal use, separately for electricity and for heat:
	\begin{equation}\label{eq:bal_el}
		f_{\text{PV},t,s} + f_{\text{WT},t,s} + f_{\text{DG,el},t,s} + p_{\text{bat},t,s}^{\text{dis}} + \delta_{t,s}^{\text{el}} = D_{t,s}^{\text{el}} + p_{\text{bat},t,s}^{\text{ch}} + f_{\text{EB,el},t,s}
	\end{equation}
	\begin{equation}\label{eq:bal_th}
		f_{\text{DG,heat},t,s} + f_{\text{EB,heat},t,s} + p_{\text{tes},t,s}^{\text{dis}} + \delta_{t,s}^{\text{th}} = D_{t,s}^{\text{th}} + p_{\text{tes},t,s}^{\text{ch}} + q_{\text{waste},t,s}
	\end{equation}
	Here $q_{\text{waste},t,s}$ is surplus heat released to the surroundings, and $\delta_{t,s}^{\text{el}}, \delta_{t,s}^{\text{th}}$ are the electricity and heat demand left unserved. Unserved demand costs $M = 10^{4}$~\euro/kWh, far more than DG electricity (about 0.7~\euro/kWh), so the model leaves demand unserved only when it cannot be supplied without exceeding the CO$_2$ cap (\Cref{sec:stochastic_formulation}). PV and wind produce at most their available output, $f_{n,t,s} \leq \rho_{n,t,s} \bar{P}_n$ for $n \in \{\text{PV}, \text{WT}\}$, and the generator and boiler at most their rated power. The generator and the boiler convert energy as
	\begin{equation}\label{eq:dg}
		f_{\text{DG,el},t,s} = \eta_\text{DG,el} f_{\text{DG,fuel},t,s}, \qquad
		f_{\text{DG,heat},t,s} = \eta_\text{DG,heat} f_{\text{DG,el},t,s}, \qquad
		f_{\text{EB,heat},t,s} = \eta_\text{EB} f_{\text{EB,el},t,s}
	\end{equation}
	with constant $\eta_\text{DG,el} = 0.25$, $\eta_\text{DG,heat} = 0.42$ and $\eta_\text{EB} = 1$; $f_{\text{DG,fuel}}$ is the energy content of the fuel burned. The site does not meter fuel or recovered heat. We therefore set $\eta_\text{DG,heat}$ to the ratio of the heat delivered to the heating network (201~MWh) to the generator output (482~MWh) in 2022. Because the heat meter also counts heat from the electric boilers, this ratio is an upper bound on the recovered heat delivered that year. The energy in each store changes from hour to hour as
	\begin{equation}\label{eq:storage}
		e_{n,t,s} = (1 - \lambda_n \Delta t)\, e_{n,t-1,s} + \eta_n^{\text{ch}} \cdot p_{n,t,s}^{\text{ch}} \Delta t - \frac{p_{n,t,s}^{\text{dis}}}{\eta_n^{\text{dis}}} \Delta t
	\end{equation}
	that is, the store loses a fraction $\lambda_n$ of its content per hour, gains what is charged and gives up what is discharged, with conversion losses. We use $\lambda_\text{bat} = 0$, $\lambda_\text{tes} = 0.005$~h$^{-1}$, $\eta_\text{bat}^{\text{ch}} = 0.98$, $\eta_\text{bat}^{\text{dis}} = 0.97$ and $\eta_\text{tes}^{\text{ch}} = \eta_\text{tes}^{\text{dis}} = 1$. The stored energy is limited by the capacity $\bar{E}_n^0 + \bar{E}_n^{\text{inv}}$, charging and discharging by $\bar{P}_n = 180$~kW, and each year ends with the same stored energy as it started. The model could charge and discharge a store at the same time, but this never lowers the cost. The annual emissions are
	\begin{equation}\label{eq:emissions}
		\text{CO}_{2,s} = \frac{\phi_\text{diesel}}{\text{LHV}_\text{diesel}} \; \sum_{t \in \mathcal{T}} f_{\text{DG,fuel},t,s} \, \Delta t
	\end{equation}
	with $\phi_\text{diesel} = 2.68$~kg~CO$_2$/L and a diesel energy content (lower heating value) of $\text{LHV}_{\text{diesel}} = 10$~kWh/L. The emissions in each year may not exceed a cap of $\overline{\text{CO}_2} = 87.6$~t. This equals 32{,}700~L of diesel, or 81.7~MWh of generator electricity per year, which is 83\% less than the generator produced in 2022 (482~MWh). The cap is an assumption for decarbonization, not an existing target, and \Cref{sec:co2_sweep} tightens it. Since the fuel cost is part of the objective, the model installs more storage than the cap requires whenever the fuel saved pays for it.

	\subsection{Using several weather years}\label{sec:stochastic_formulation}

	Each of the eleven weather years 2015--2025 is one scenario with complete hourly PV, wind and demand profiles, and each is given the same probability ($N_s = 11$, $\pi_s = 1/11$). The cap applies to every year separately,
	\begin{equation}\label{eq:co2cap}
		\text{CO}_{2,s} \leq \overline{\text{CO}_2} \quad \forall\, s \in \mathcal{S},
	\end{equation}
	and not to the average over the years, $\sum_{s} \pi_s \text{CO}_{2,s}$. An average cap would let some years exceed the limit and could not be compared with a design sized on one year. There is no slack on the cap itself. If a design cannot keep a year below the cap, the model leaves demand unserved at the penalty $M$ instead, so the cap always holds, and the unserved demand shows by how much it would otherwise be exceeded. In effect, the design must work in every year, while the cost is averaged over the years. When the cap does not bind, the storage size balances the fuel savings over all years; when it binds, the most demanding year sets the size. We call this the stochastic design. A single-year design is the same model with only one year ($N_s = 1$).

	\paragraph{Cross-year evaluation} To see how a design performs in years it was not sized for, we fix its storage capacities and run the operation model, including the cap (\Cref{eq:co2cap}), in each of the eleven years. For a single-year design, ten of these years are new. The stochastic design has seen all eleven years, so we test it on an unseen year by sizing it without the most demanding year (\Cref{sec:co2_sweep}). A design that is too small does not make the model infeasible; it leaves some demand unserved, $\sum_t (\delta_{t}^\text{el} + \delta_{t}^\text{th})\,\Delta t > 0$. We then say that the design \emph{fails} in that year. Since the generator is large enough, this is not a physical shortage: it is the energy that could only be supplied by exceeding the cap.

	Treating past years as equally likely ignores the warming trend on Svalbard \cite{nccs2019climate}. It does capture the observed differences between years, and hourly climate projections for the site are not available.
	
	\subsection{Implementation}\label{sec:implementation}
	
	The optimization model is implemented in Julia using JuMP \cite{dunning2017jump}. The energy-system topology and constraints are constructed using the EnergyModelsX framework \cite{energymodelsbase}. Scenario-based operational profiles are represented using the TimeStruct.jl time-structure library \cite{timestruct2025}, which allows the stochastic and deterministic instances to share a common case-building interface. The stochastic program is solved in its extensive form as a single LP, without decomposition, with the barrier algorithm of FICO Xpress (relative duality-gap tolerance $10^{-5}$, default feasibility tolerances, no crossover). All analyses use hourly resolution over a full year (8760 time steps per scenario). The time structure consists of one strategic period of $H = 20$~years, within which each 8760~h operational year represents one year of operation, so that operating costs and emissions are accounted for per year and discounted as in \Cref{eq:discount}.
	
	\subsection{Input data}\label{sec:data_prep}
	
	Each scenario needs one year of hourly PV and wind output and of electricity and heat demand. We build these from metered site data, the MET Norway weather station at Isfjord Radio \cite{frost}, a wind-resource assessment for the site, and NASA POWER, a global weather dataset \cite{nasapower}. The study covers 2015--2025, the years with complete hourly station records. Missing hours and years without meters are filled with a regression model (gradient-boosted trees \cite{friedman2001greedy,pedregosa2011scikit}), tested on years not used to train it. All series are in UTC+1, and 29~February is removed. The scenarios are therefore partly reconstructed; Table~S1 in the Supplementary Material shows which parts are measured, modelled or rescaled.

	\paragraph{PV production} The ground-mounted bifacial array (198~kWp) and the roof arrays are metered hourly. In 2025, their first full year, they produced 574~kWh per kWp installed. A performance assessment of the site found that the ground array performs well (performance ratio about 92\%) and that PVsyst \cite{pvsyst} simulations with generic weather data overestimate its yield by about one third. We therefore use the measured output for 2025, per kWp of the 298~kWp installed. For 2015--2024, a regression model trained on the measured output estimates the output from NASA POWER irradiance, albedo, temperature, wind speed and sun position. Trained on 2025, the model predicts the energy of January--June 2026 within 2.6\%; trained on January--June 2026, it predicts 2025 within 7.7\% (Table~S2). The modelled yield differs between years only from 547 to 593~kWh/kWp, which is within this error, so the model cannot tell whether one year was sunnier than another. This matters little, because PV supplies about 170~MWh/yr and wind about 400~MWh/yr.

	\paragraph{Wind} Since no turbines are installed, the wind input is simulated turbine output. The wind-resource assessment gives the hourly output of three small turbines (18~m hub height, 80~kW in total) for 2011--2022. It starts from a global weather dataset (CFSv2 \cite{saha2014cfsv2}) and adjusts it to the local station and to the terrain at the turbine sites. The turbines would produce on average about 58\% of their rated output. This is high because their rotors are large for their rated power (about 130~W per m$^2$ of rotor area) and the mean wind speed is about 7~m/s.

	The assessment gets the amount of wind right but not its timing. Compared with hourly measurements at the station (10~m above ground, since September 2014), its output changes far more from one hour to the next: the correlation between consecutive hours is 0.42, against 0.89 measured. As a result, calm spells, when the turbines produce less than 10\% of their rated output, last on average 1.7~h (longest 20~h) in the assessment but 3.9~h (longest 56~h) in the measurements (Table~S3). Storage has to bridge these calm spells, so their length matters for the design.

\begin{figure}[H]
		\centering
		\includegraphics[width=\linewidth]{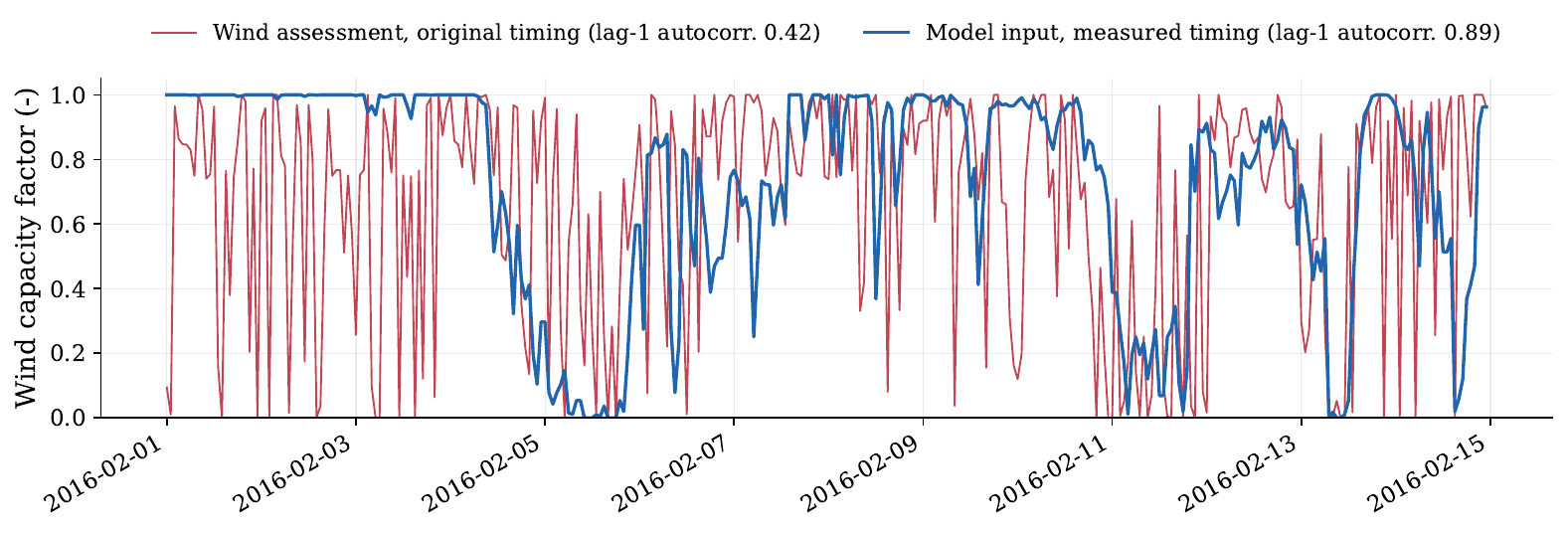}
		\caption{Hourly wind capacity factor over two weeks in February 2016: the wind-resource assessment with its original timing and the model input, with timing from the station measurements mapped onto the distribution of the assessment. Both series have the same capacity-factor distribution.}
		\label{fig:wind_timing}
	\end{figure}

	We therefore take the amount of wind from the assessment and the timing from the station, using quantile mapping \cite{gudmundsson2012downscaling}. Within each calendar month, an hour whose measured wind speed is exceeded in, say, 30\% of that month's hours is given the turbine output that the assessment exceeds in 30\% of its hours for that month (2011--2022 pooled). The result has the same distribution of output as the assessment but follows the measured sequence of calm and windy periods (\Cref{fig:wind_timing}). Because the station measures at 10~m rather than at hub height, calm and windy periods at the turbines may last slightly longer than in our input. Gaps of up to three hours are interpolated, and the remaining 18 missing hours (in 2019) are filled in the same way from NASA POWER wind.
	
	\paragraph{Electricity and heat demand} Hourly electricity use has been metered since September 2021 and hourly heat delivered to the heating network since November 2021, both until October 2025. The heat meter records all heat delivered, from the generator and from the electric boilers. The electricity used by the boilers has its own meter and is not counted as electricity demand. The heat meter gives cumulative readings, so hourly heat is the difference between consecutive readings. Missing, stuck or implausible readings are treated as gaps, and gaps of up to seven days are filled so that the total energy across the gap is kept. After this cleaning, about 99\% of the hours of 2022--2024 are measured values.

\begin{figure}[H]
		\centering
		\includegraphics[scale=0.4]{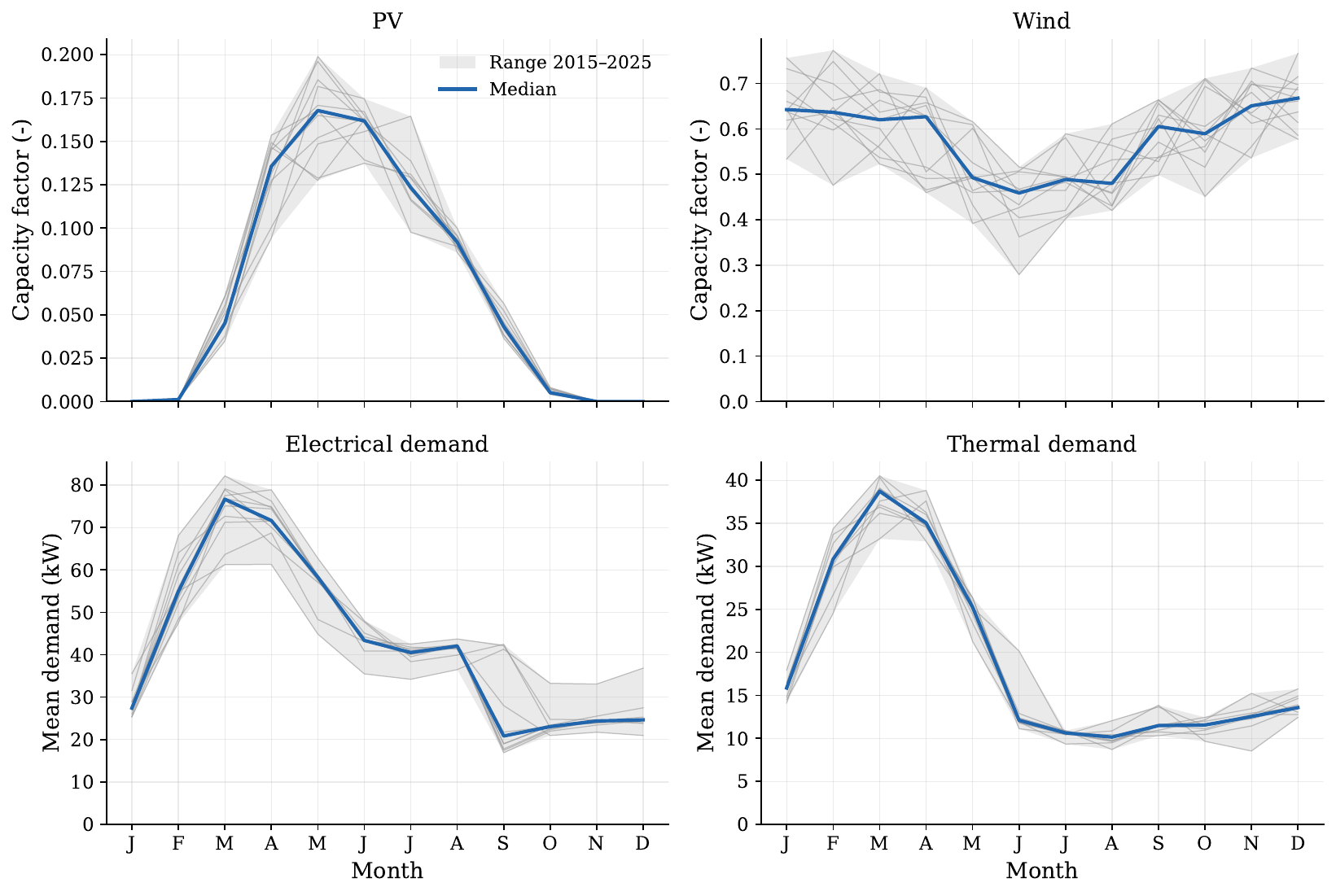}
		\caption{Monthly means of the hourly input profiles for each weather year 2015--2025 (thin lines), their median (thick line) and the range across years (shaded). PV and wind are per-unit capacity factors; demand is at the 2024 level.}
		\label{fig:input_data}
	\end{figure}

	For the other years and the remaining hours, a regression model estimates demand from NASA POWER temperature and wind speed (also their averages over the previous 24~h and 72~h), the time of day, week and year, and whether the site is staffed. Measured demand fell between 2022 and 2024, from 477 to 379~MWh of electricity and from 201 to 166~MWh of heat, mainly because less energy was used outside the tourist season. Since we want to compare weather years, not this trend, all years are expressed at the 2024 level: measured hours are scaled to it, and the regression model uses it for the other years. The regression model gives smoother hourly patterns than the measurements. We therefore add to each modelled day the hour-by-hour deviations of a randomly chosen measured day from the same month and occupancy (staffed or not), which restores realistic short-term fluctuations. Apart from the seasons, weather explains little of the demand, so the years differ mainly in when demand peaks occur and how high they are. Annual demand ranges from 358 to 389~MWh of electricity and from 159 to 172~MWh of heat (Table~S4). \Cref{fig:input_data} summarizes all four input series.
	
	\subsection{Base case}\label{sec:base_case}
	
	The base case has 298~kWp of PV and 80~kW of wind, a battery capex of 250~\euro/kWh (lifetime 15~years) and a TES capex of 20~\euro/kWh (30~years) \cite{dea_storage}, a diesel price of 1.71~\euro/L \cite{ssb_fuel}, a discount rate of 7\% and a horizon of 20~years; all parameters are listed in Table~S5 of the Supplementary Material. Only the storage sizes are decided by the model. The site already has a 400~kWh battery and a 280~kWh TES, but we size storage from scratch ($\bar{E}_\text{bat}^0 = \bar{E}_\text{tes}^0 = 0$). This answers what to install when the existing units reach the end of their life, applies to other sites, and keeps the comparison between designs independent of what is installed today.
	
	\section{Results}\label{sec:results}
	
	All results use the base case unless stated otherwise. Costs are discounted totals over 20~years of the storage investment (\Cref{eq:capex_factor}) and the diesel fuel (\Cref{eq:discount}), averaged over the eleven years.

	\subsection{Results at the base cap}\label{sec:stochastic}

	At the base cap of 87.6~t~CO$_2$/yr, the cap does not limit any single-year design: the generator produces between 55.6~MWh/yr (2022) and 78.7~MWh/yr (2024), below the 81.7~MWh/yr allowed. Storage is therefore sized only to save fuel, and the best size differs considerably between years (\Cref{tab:stochastic_results}): by a factor of 1.5 for the TES and 1.3 for the battery.

\begin{figure}[H]
		\centering
		\includegraphics[width=\linewidth]{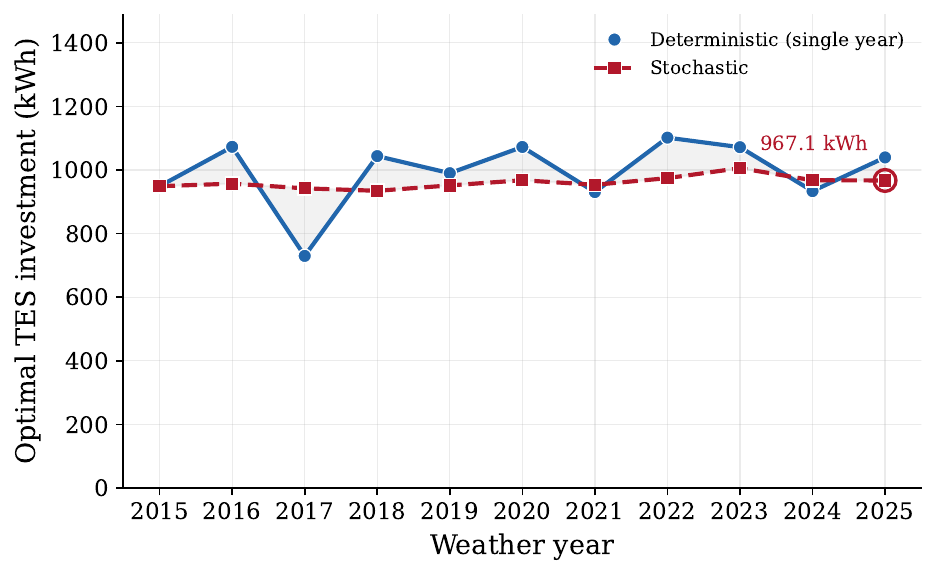}
		\caption{TES size for each weather year: single-year design (circles) and stochastic design sized on all years from 2015 up to that year (squares).}
		\label{fig:stochastic_tes_comparison}
	\end{figure}

\begin{figure}[H]
		\centering
		\includegraphics[width=\linewidth]{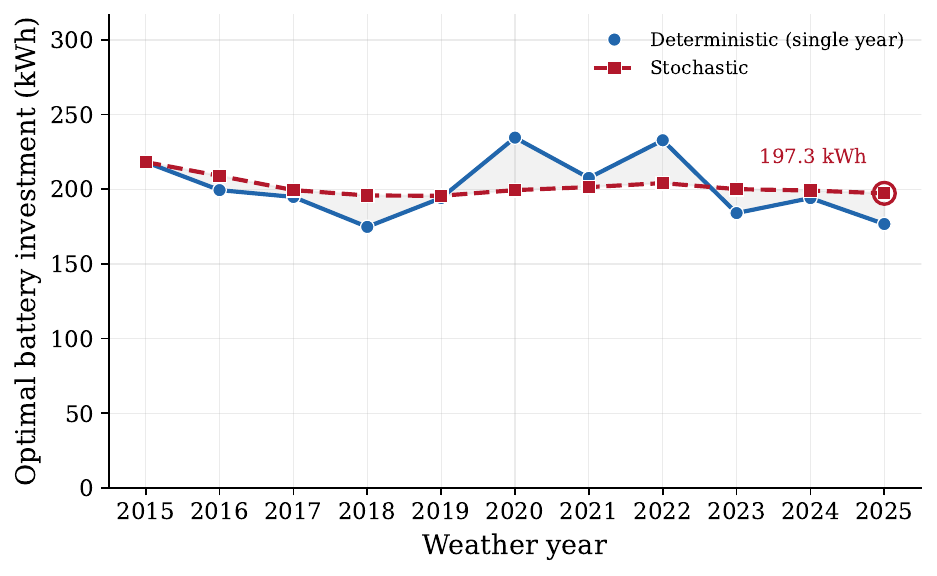}
		\caption{Battery size for each weather year: single-year design (circles) and stochastic design sized on all years from 2015 up to that year (squares).}
		\label{fig:stochastic_bat_comparison}
	\end{figure}

	The stochastic design, sized on all eleven years, has 197.3~kWh of battery and 967.1~kWh of TES, close to the mean of the single-year designs. This is expected: when the cap does not bind, the design balances the fuel savings over all years. Its generator output averages 67.7~MWh/yr, and in 2024 it uses 96\% of the cap. \Cref{fig:stochastic_tes_comparison,fig:stochastic_bat_comparison} show the stochastic design for growing sets of years, starting with 2015 and adding one year at a time. From three years onwards, both sizes stay within about 4\% of the final design, a much narrower range than that of the single-year designs. This shows stability for this order of years; it is not a statistical result. In all designs, the TES is 3.7 to 6.0 times larger than the battery in kWh, but the battery accounts for most of the investment (about 59 against 18~k\euro{} in the stochastic design).

	\begin{table}[H]
		\centering
		\caption{Storage sizes of the stochastic design and of the eleven single-year designs, 2015--2025 (80~kW of wind, base CO$_2$ cap). For the stochastic design, DG output is the average over the eleven years. The cap allows 81.7~MWh/yr.}
		\label{tab:stochastic_results}
		\begin{tabular}{lrrr}
			& Single-year mean & Single-year range & Stochastic \\
			\hline
			$\bar{E}_\text{bat}^{\text{inv}}$ (kWh) & 201.0 & 174.8--234.6 & 197.3 \\
			$\bar{E}_\text{tes}^{\text{inv}}$ (kWh) & 994.1 & 729.8--1101.8 & 967.1 \\
			DG electricity output (MWh/yr) & 67.4 & 55.6--78.7 & 67.7 \\
		\end{tabular}
	\end{table}
	
	\paragraph{Cross-year evaluation}\label{sec:out_of_sample} When every design is run in every year, all eleven single-year designs and the stochastic design meet the full demand in all years. The stochastic design has the lowest total cost, about 584~k\euro{}, of which 87\% is fuel; this is expected, since it was optimized for exactly these years. The single-year designs cost at most 0.2\% more, although their sizes range from 175 to 235~kWh of battery and from 730 to 1102~kWh of TES. If we accept a cost 1\% above the lowest, the battery can be anywhere from 135 to 282~kWh and the TES from 492 to 1732~kWh, still meeting the cap in every year. In other words, the cost is almost flat over a wide range of sizes, and at the base cap it hardly matters which year is used for sizing.
	
	\subsection{Tighter CO$_2$ caps}\label{sec:co2_sweep}
	
\begin{figure}[H]
		\centering
		\includegraphics[width=\linewidth]{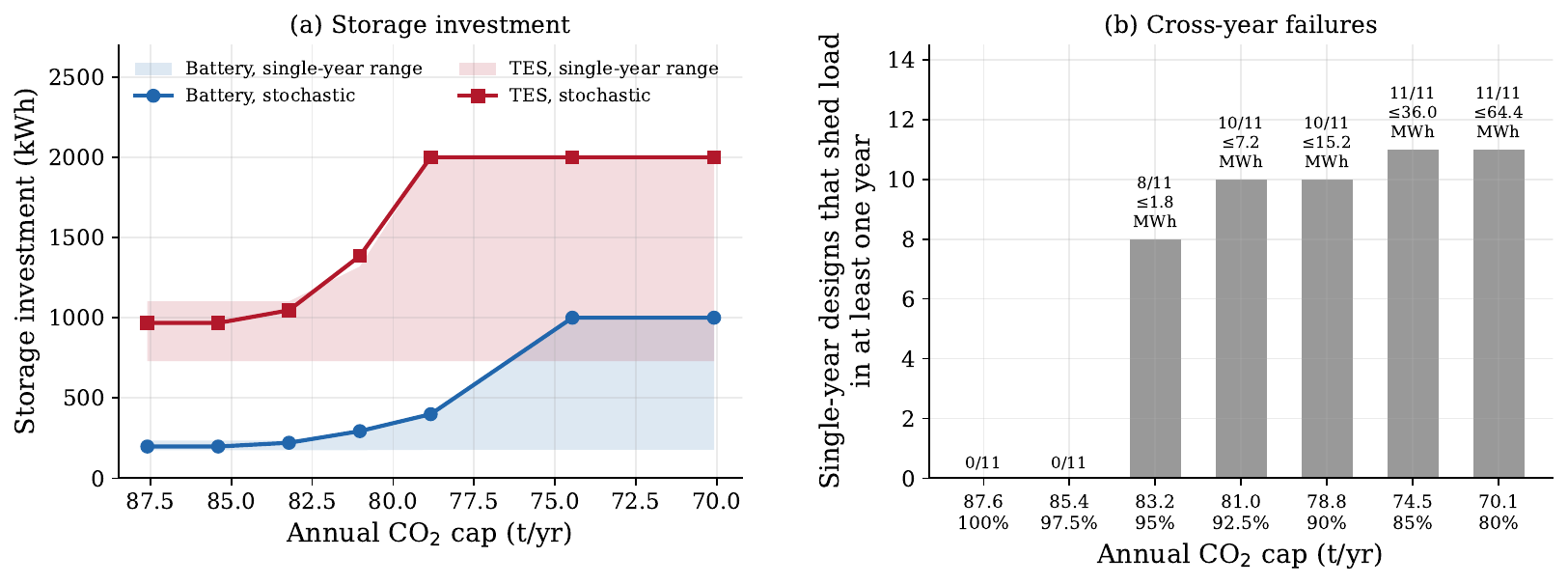}
		\caption{(a) Stochastic storage investment (lines) and range of the single-year optima (shaded) as the annual CO$_2$ cap is tightened from 87.6~t (base) to 70.1~t. (b) Number of single-year designs that fail (leave demand unserved) in at least one weather year, with the largest unserved energy of one design summed over all years.}
		\label{fig:co2_sweep}
	\end{figure}

	To see what happens when the cap binds, we repeat the analysis with the cap reduced to 97.5, 95, 92.5, 90, 85 and 80\% of its base value (\Cref{tab:co2_sweep,fig:co2_sweep}). At 97.5\%, nothing changes: 2024, the most demanding year, uses only 96\% of the base cap, so all designs are the same as at the base cap.

\begin{figure}[H]
		\centering
		\includegraphics[scale=0.6]{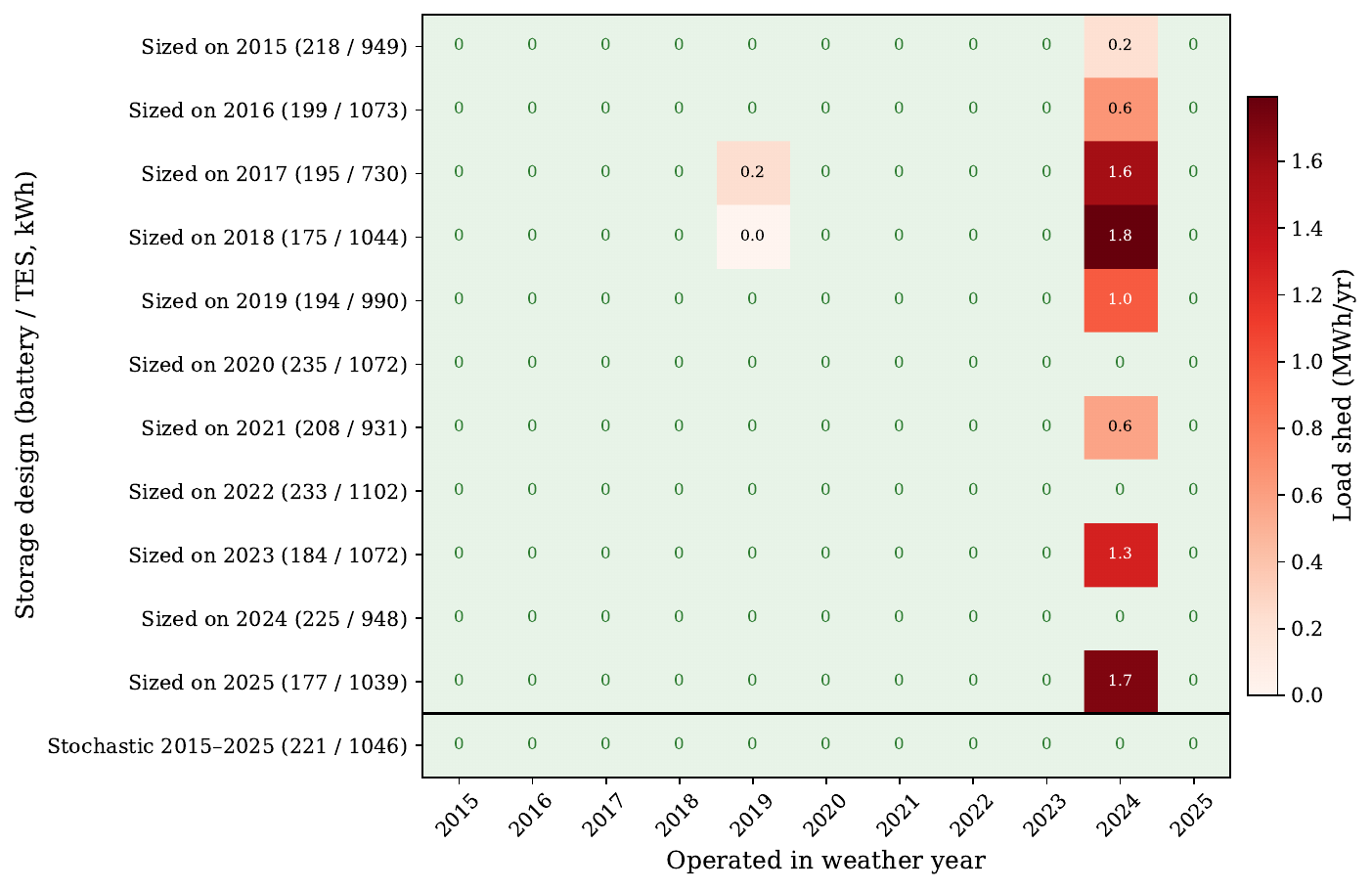}
		\caption{Unserved energy (load shed) when each design (rows; battery / TES size in kWh), sized at 95\% of the base CO$_2$ cap, is run in each weather year (columns) under the same cap. Green cells: the cap is met with all demand served. Rows above the line are single-year designs; the bottom row is the stochastic design over 2015--2025. At the base cap and at 97.5\%, every design meets the cap in every year.}
		\label{fig:out_of_sample}
	\end{figure}

	From 95\% on, the cap binds in the most demanding years, and the single-year designs start to fail. At 95\%, eight of the eleven fail in at least one other year, and at 92.5 and 90\%, ten of the eleven. At these two caps, only the 2024 design never fails, and the stochastic design is close to it; at 90\% the two are identical. At 95\% (\Cref{fig:out_of_sample}), the failures occur in 2024 and, for two designs, also in 2019. The unserved energy is small, at most 1.8~MWh per design over all eleven years. At 92.5\%, failures also occur in 2020. Designs that never fail cost more as the cap tightens: at 95\%, at most 0.3\% more than those that fail, and at 90\%, 4--7\% more (counting storage and fuel, but not the unserved energy of the failing designs).

	2024 is not the hardest year because it is a measured year: the modelled years 2018--2020 are nearly as demanding, and the measured years 2022 and 2023 are the least demanding. Its annual wind and demand are close to average (Table~S4), so what makes it demanding is probably the timing of its demand and wind within the year, not its annual totals.

	To test the stochastic design on a year it has not seen, we also size it at 95\% on the ten years without 2024 and then run it in 2024. It meets the cap in the ten years but leaves 0.7~MWh unserved in 2024. Sized without 2019 instead, it is the same as the full design. The stochastic design therefore meets the cap in every year it was sized on, but not in a year more demanding than any of them, and only the most demanding year determines it.

	Between the base cap and 90\%, both storage sizes roughly double, and at 90\% the TES reaches its upper limit of 2000~kWh (\Cref{sec:sensitivity} shows how this depends on the heat loss). Average emissions fall by 1.1, 3.9 and 6.6~t~CO$_2$/yr at 95, 92.5 and 90\%. Together with the cost increases in \Cref{tab:co2_sweep}, this gives an average abatement cost, the cost per tonne of CO$_2$ avoided, of about 39, 205 and 454~\euro/t (costs and emissions both discounted over $H$). The existing 400~kWh battery would be large enough for the stochastic design down to 90\%. At 85 and 80\%, both stores are at their limits, and even the stochastic design leaves demand unserved: in 2024 at 85\%, and in 2018, 2019 and 2024 at 80\%. Below about 90\% of the base cap, storage alone cannot meet the cap, and more renewable capacity is needed (\Cref{sec:wind_sweep}).
	
	\begin{table}[H]
		\centering
		\caption{Stochastic design and cross-year performance of the eleven single-year designs as the annual CO$_2$ cap is tightened (80~kW of wind). Diesel is the average use of the stochastic design over the eleven years. The fifth column counts the single-year designs that fail in at least one year; in parentheses is the largest unserved energy of one design, summed over all years. Cost change is relative to the base cap. At 85 and 80\%, both stores are at their limits and the stochastic design itself leaves 0.6 and 9.7~MWh unserved; no cost change is given, since unserved energy is not priced.}
		\label{tab:co2_sweep}
		\begin{tabular}{lrrrrr}
			CO$_2$ cap & Battery & TES & Diesel & Single-year designs & Cost \\
			(t/yr) & (kWh) & (kWh) & (L/yr) & that fail (max.\ MWh) & change \\
			\hline
			87.6 (100\%) & 197.3 & 967.1 & 27{,}067 & 0 of 11 (0) & -- \\
			85.4 (97.5\%) & 197.3 & 967.1 & 27{,}067 & 0 of 11 (0) & +0.00\% \\
			83.2 (95\%) & 220.7 & 1046.3 & 26{,}644 & 8 of 11 (1.8) & +0.08\% \\
			81.0 (92.5\%) & 293.2 & 1384.9 & 25{,}607 & 10 of 11 (7.2) & +1.51\% \\
			78.8 (90\%) & 398.8 & 2000.0 & 24{,}610 & 10 of 11 (15.2) & +5.62\% \\
			74.5 (85\%) & 1000.0 & 2000.0 & 23{,}090 & 11 of 11 (36.0) & -- \\
			70.1 (80\%) & 1000.0 & 2000.0 & 22{,}857 & 11 of 11 (64.4) & -- \\
		\end{tabular}
	\end{table}
	
	\subsection{Wind capacity}\label{sec:wind_sweep}
	
\begin{figure}[H]
		\centering
		\includegraphics[width=\linewidth]{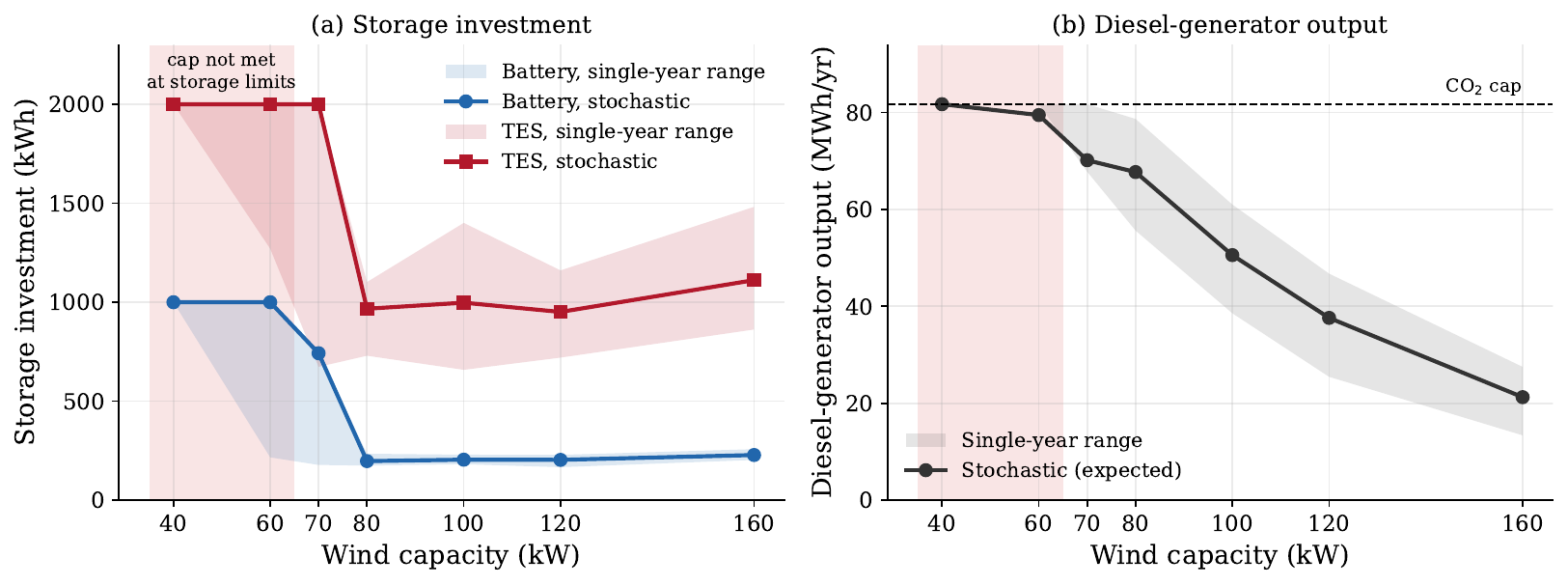}
		\caption{(a) Storage size of the stochastic design (lines) and range of the single-year designs (shaded) against installed wind capacity at the base CO$_2$ cap. In the red region, the cap cannot be met in every year even with the largest storage allowed. (b) Average generator output of the stochastic design and range of the single-year designs; the dashed line is the output allowed by the cap.}
		\label{fig:wind_sweep}
	\end{figure}

	\Cref{fig:wind_sweep} repeats the sizing at the base cap for 40 to 160~kW of wind. With less wind than in the base case, storage has to make up for it, and soon cannot. At 70~kW, the cap is still met in every year, but the demanding years need much more storage: the 2024 design has 742~kWh of battery, and the 2019, 2020 and 2024 designs have the TES at its 2000~kWh limit. The stochastic design is the same as the 2024 design. At 60~kW, the cap cannot be met in four years (2018--2020 and 2024) even with the largest storage allowed, and at 40~kW in no year; the stochastic design then simply sits at the limits.
	
	With more wind than in the base case, the generator output falls further, from 67.7 to 21.3~MWh/yr at 160~kW. Storage, now sized only to save fuel, changes little (from 205/998 to 228/1112~kWh of battery/TES), so above 80~kW the storage size hardly depends on the wind capacity. Since wind output scales with capacity, the sweep also shows the effect of a lower wind yield than assessed. The assessment includes wake losses but no downtime, icing or electrical losses. A yield 12.5\% lower almost quadruples the battery, and 25\% lower makes the cap impossible to meet in four years.
	
	\subsection{Sensitivity analysis}\label{sec:sensitivity}
	
	Below we conduct a sensitivity analysis of the results, where \Cref{tab:sensitivity} changes one assumption at a time.
	
	\paragraph{Costs} The storage size responds moderately to costs. A diesel price of 1.20 or 2.40~\euro/L changes the battery by $-25$ and $+28\%$ and the TES by $-20$ and $+25\%$. A 30\% higher battery cost reduces the battery by 17\% and leaves the TES almost unchanged. A three times higher TES cost, closer to the cost of a small tank on Svalbard, halves the TES. In all cost cases, the cap is met in every year.
	
	\paragraph{TES heat loss} As the heat loss rises from 0.1 to 0.5, 1 and 2\% per hour, the TES shrinks from 1101 to 967, 856 and 673~kWh, while the battery stays at 195--201~kWh. At 95\% of the cap, a leakier tank means a larger battery: 202, 221, 244 and 324~kWh for the four losses. With a well-insulated tank (0.1\% per hour), the design at 95\% of the cap is practically the same as at the base cap. In other words, a well-insulated tank sized only to save fuel already gives the extra flexibility that the tighter cap needs.
	
	\paragraph{Wind timing and availability} With the same output distribution, the timing of the wind alone changes the design considerably. With the timing of the wind-resource assessment, whose calm spells are too short (Table~S3), the battery is 24\% smaller than with the measured timing; with the smoother reanalysis timing, it is 41\% larger. The measured persistence lies between the two (correlation between consecutive hours 0.42 and 0.98, against 0.89 measured), so these series show how large the effect can be, not plausible alternatives. If the turbines stop from May to August, as the bird-breeding restriction may require, 80~kW of wind is not enough to meet the cap even with the largest storage allowed (23~MWh/yr unserved).
	
	\paragraph{Demand level} At the 2022 demand level (26\% more electricity, 21\% more heat), 80~kW of wind is not enough to meet the cap even with the largest storage allowed (38~MWh/yr unserved). The base-case wind capacity is therefore enough only if demand stays near the 2024 level.
	
	\begin{table}[H]
		\centering
		\caption{Stochastic design at 80~kW of wind when one input is changed from its base value. The first column gives the input and how it is changed; the other columns give the resulting storage design and the average DG output over the eleven years. Numbers in parentheses are the change in each result from the baseline: the base case in the first block and the 95\% reference in the second.}
		\label{tab:sensitivity}
		\begin{tabular}{lrrr}
			Changed input (base $\rightarrow$ case) & Battery (kWh) & TES (kWh) & DG output (MWh/yr) \\
			\hline
			\multicolumn{4}{l}{\textit{Base CO$_2$ cap}} \\
			Base case & 197.3 & 967.1 & 67.7 \\
			Diesel price 1.71 $\rightarrow$ 1.20~\euro/L & 148.4 ($-$25\%) & 772.0 ($-$20\%) & 70.6 (+4\%) \\
			Diesel price 1.71 $\rightarrow$ 2.40~\euro/L & 251.8 (+28\%) & 1207.8 (+25\%) & 65.4 ($-$3\%) \\
			Battery capex 250 $\rightarrow$ 325~\euro/kWh & 164.1 ($-$17\%) & 956.5 ($-$1\%) & 69.2 (+2\%) \\
			TES capex 20 $\rightarrow$ 60~\euro/kWh & 194.1 ($-$2\%) & 494.4 ($-$49\%) & 69.8 (+3\%) \\
			TES heat loss 0.5 $\rightarrow$ 0.1\%/h & 200.9 (+2\%) & 1100.6 (+14\%) & 66.5 ($-$2\%) \\
			TES heat loss 0.5 $\rightarrow$ 1\%/h & 197.2 (0\%) & 855.6 ($-$12\%) & 68.7 (+2\%) \\
			TES heat loss 0.5 $\rightarrow$ 2\%/h & 195.4 ($-$1\%) & 673.4 ($-$30\%) & 70.4 (+4\%) \\
			Wind timing: measured $\rightarrow$ assessment & 150.1 ($-$24\%) & 757.9 ($-$22\%) & 65.2 ($-$4\%) \\
			Wind timing: measured $\rightarrow$ reanalysis & 278.5 (+41\%) & 1382.8 (+43\%) & 69.0 (+2\%) \\
			No wind May--August & \multicolumn{3}{c}{cap not met at the bounds (23~MWh/yr unserved)} \\
			Demand 2024 $\rightarrow$ 2022 level & \multicolumn{3}{c}{cap not met at the bounds (38~MWh/yr unserved)} \\
			\hline
			\multicolumn{4}{l}{\textit{95\% of the base CO$_2$ cap}} \\
			Reference (TES loss 0.5\%/h) & 220.7 & 1046.3 & 66.7 \\
			TES heat loss 0.5 $\rightarrow$ 0.1\%/h & 201.7 ($-$9\%) & 1100.9 (+5\%) & 66.5 (0\%) \\
			TES heat loss 0.5 $\rightarrow$ 1\%/h & 243.9 (+11\%) & 1073.0 (+3\%) & 66.7 (0\%) \\
			TES heat loss 0.5 $\rightarrow$ 2\%/h & 324.3 (+47\%) & 1101.8 (+5\%) & 66.3 ($-$1\%) \\
			Sized without 2019 & 220.7 (0\%) & 1046.2 (0\%) & -- \\
			Sized without 2024 & 199.4 ($-$10\%) & 1004.1 ($-$4\%) & -- \\
		\end{tabular}
	\end{table}
	
	\section{Discussion}\label{sec:discussion}
	
	This section discusses five findings, what they mean in practice, and the limitations of the study.
	
		\paragraph{The sizing year matters only when the cap binds} At the base cap, the system stays below the cap in every year, and storage is purely an investment to save fuel. The total cost is almost flat over a wide range of storage sizes (\Cref{sec:out_of_sample}), so sizing on one year carries little risk: every single-year design meets the cap in every year, and the stochastic design is close to their average. Once the cap binds in the most demanding years, this changes. The stochastic design is then set by the hardest year, here 2024, and most single-year designs fail in at least one other year (\Cref{sec:co2_sweep}). The change is sudden: no design fails at 97.5\% of the base cap, eight of eleven fail at 95\%, and ten at 92.5 and 90\%. Where it happens depends on the TES heat loss. With a well-insulated tank (0.1\% per hour), the design at 95\% of the cap is practically the same as at the base cap (\Cref{sec:sensitivity}), so we expect the change to occur at a tighter cap, but for the same reason. A planner cannot know in advance how close future years will come to the cap, so sizing on all available years is a cheap safeguard. At the base cap it costs no more than the best single-year design, and near the cap it meets the cap in every observed year, where most single-year designs do not. This holds only for the years used in the sizing: a design sized without 2024 fails in 2024 (\Cref{sec:co2_sweep}). Note also that a strict per-year cap with no unserved demand makes the stochastic design follow the worst year by construction. With a carbon price or a target for the expected energy not served (EENS) instead, the design would trade investment against expected operating cost and could be smaller than the worst-year design.
	
	\paragraph{Storage cannot replace wind} Tightening the cap by 10\% doubles both stores, with the TES at its limit, and raises the average abatement cost to about 450~\euro/t; at 85\% of the cap, no storage within the limits is enough. In contrast, reducing the wind from 80 to 70~kW almost quadruples the battery, and at 60~kW the cap cannot be met in four of eleven years even with the largest storage allowed (\Cref{sec:wind_sweep}). The same happens at 80~kW if demand returns to its 2022 level (\Cref{sec:sensitivity}). Wind capacity therefore decides whether the cap can be met in every year, while storage mainly lowers the cost of meeting it. Jointly optimizing wind and storage would need wind cost data for the site and is left for future work.
	
	\paragraph{Battery and TES have different roles} The TES stores heat for about a tenth of the battery cost per kWh, so it is the larger store: about four to six times the battery at the base heat loss of 0.5\% per hour. Both grow at a similar rate as the cap tightens, until the TES reaches its limit at 90\%. How much the battery must provide depends on the tank insulation. With a leaky tank (2\% per hour), the battery at 95\% of the cap is 47\% larger than with the base loss (324 instead of 221~kWh); with a well-insulated tank (0.1\% per hour), it hardly changes from the base cap (\Cref{sec:sensitivity}). The battery is the only store that can serve the electricity demand, and through the boiler it can also serve heat. But a well-insulated tank can take over much of the extra storage that a tighter cap needs, at far lower cost.
	
	\paragraph{The timing of the wind input matters} With the same output distribution, the timing of the wind-resource assessment, whose calm spells are too short, gives 24\% less battery than the measured timing, and the smoother reanalysis timing gives 41\% more (\Cref{sec:sensitivity}). These two series show how large the effect can be rather than the likely range, since the measured timing is the best estimate for the site. Hourly wind series from resource assessments or reanalysis should therefore be checked against measurements for how long calm and windy periods last before they are used to size storage.
	
	\paragraph{Number of weather years} At the base cap, the stochastic design hardly depends on the number of years: from three years onwards, it stays within about 4\% of the full design (\Cref{fig:stochastic_tes_comparison,fig:stochastic_bat_comparison}), for this order of years and these reconstructed inputs. When the cap binds, the design is set by the most demanding year, so a longer record with a harder year could raise it. The design should be checked again as new years are observed.
	
	\paragraph{Practical implications} For Arctic off-grid sites planning to cut diesel use, three points follow. When emission targets are strict or largely driving the decarbonization project, capacity should be sized so that the target can be met in the most demanding observed year. Storage should be sized together with it, using all available years; a single reference year risks unmet demand once the emission limit is tight. And the electric boiler is not a side component: it is what lets electricity, stored or not, replace the heat that the diesel generator used to supply.
	
	\paragraph{Limitations} On the technology side, the electric boiler is resistive ($\eta_\text{EB} = 1$). A heat pump with a seasonal COP of 2--3 would need less electricity for heat and would probably shift the mix towards the battery. Long-term storage such as hydrogen or fossil-free liquid fuels \cite{temiz2022unique} and flexible demand are not included and could replace part of the battery and TES. Bio-based fuels such as hydrotreated vegetable oil (HVO) can run in existing diesel engines with little or no modification \cite{hartikka2012hvo}, and alternative fuels have been assessed as diesel replacements in remote northern communities \cite{mcfarlan2018techno}. With such a fuel as backup, the cap would no longer be a hard limit but a trade-off between storage and a fuel that costs more than diesel; the case with a 40\% higher fuel price (\Cref{sec:sensitivity}) indicates how the design would respond.
	
	On the modelling side, the generator has constant efficiency and no minimum load, and the battery inverter is assumed to keep the grid stable when the generator is off. Storage cost is linear in size, so the optimal sizes are continuous values. Since the cost is almost flat around the optimum (\Cref{sec:out_of_sample}), rounding to available battery modules and tank sizes costs little; such flat cost surfaces are common in capacity planning \cite{neumann2021near}. The TES heat loss of 0.5\% per hour is an assumption; \Cref{sec:sensitivity} shows its effect. The operation knows the weather of the whole year in advance. With real forecasts, fuel savings would be smaller and more storage might be needed, which a rolling-horizon simulation could test. Battery ageing and cold-temperature effects are not modelled. Because of the high penalty, the CO$_2$ cap acts as a hard limit, so unserved energy measures how far the cap would be exceeded, not how reliable the supply is. A penalty on emissions above the cap, or a reliability target such as EENS, would allow this to be traded against cost.
	
	On the data side, the eleven years are treated as equally likely and the climate as unchanging, although the Arctic is warming much faster than the globe \cite{rantanen2022arctic} and Svalbard has warmed by 3--5\textdegree C since 1971 \cite{nccs2019climate}. For a real installation, climate-adjusted scenarios and new assessments as more years are observed are recommended. With eleven years, the most demanding year is only the worst of a small sample. Cost parameters are varied one at a time only (\Cref{sec:sensitivity}). The storage costs include no extra cost for Arctic installation, and the diesel price is a mainland figure; the price at the site differs because of tax and transport. All years use the 2024 demand level, and no carbon price is applied. Finally, the input series are partly reconstructed (Table~S1). Model errors, the random choice of demand deviations, the coarse NASA POWER grid, the 10~m station height and the month-by-month quantile mapping, which does not keep the link between wind, PV and demand, add uncertainty whose effect on the design has not been quantified.
	
	\section{Conclusion}\label{sec:conclusion}
	
	This paper sized battery and thermal storage for an off-grid Arctic site where a diesel generator with heat recovery supplies both electricity and heat, and an electric boiler links the two. We used a two-stage stochastic program over eleven weather years (2015--2025) for Isfjord Radio on Svalbard. PV and demand were built from metered site data, and the wind input combines the output of a wind-resource assessment with the timing of measured wind at the nearby weather station. Our main conclusions are:
	\begin{enumerate}
		\item At the base emission cap, which 80~kW of wind and the existing PV meet in every year, storage is sized only to save fuel. Designs sized on different years differ by up to 50\% in TES capacity but by at most 0.2\% in cost, all meet the cap in every year, and the stochastic design (197~kWh battery, 967~kWh TES) is close to their mean.
		\item Once the cap binds, the most demanding year sets the design. Tightening the cap by 5--10\% raises the stochastic design to 221--399~kWh of battery and 1046--2000~kWh of TES, while eight to ten of the eleven single-year designs fail in at least one other year. Below about 90\% of the base cap, storage alone cannot meet the cap.
		\item Storage cannot replace wind capacity. With 70~kW of wind, the cap is met only with almost four times the battery; with 60~kW, it cannot be met in four of eleven years even with the largest storage allowed. Above 80~kW, the storage size changes little.
		\item The TES provides cheap bulk heat storage, while the battery serves both electricity and heat through the boiler. How the extra storage for a tighter cap is split between them depends on how well the tank is insulated.
		\item The timing of the wind input matters: with the same annual output, wind series whose calm spells are on average shorter (1.7~h) or longer (10~h) than measured (3.9~h) give 0.76 and 1.41 times the battery found with the measured timing. A summer stop of the turbines would make the cap impossible to meet with 80~kW of wind.
	\end{enumerate}
	
	\section*{Data and code availability}
	The optimization model, the scripts for all experiments and the hourly input profiles for 2011--2020, which cover the years 2015--2020 of the study window and contain no metered data, are available at \url{https://github.com/SINTEF-Industri/Arctic-Storage-Sizing}. The profiles for 2021--2025, which contain metered PV, electrical-load and thermal-load data, and the wind-resource assessment for Isfjord Radio are subject to a data-sharing agreement with the site operator and can be shared upon reasonable request. The weather-station observations (MET Norway, CC BY 3.0 NO) and the NASA POWER reanalysis are publicly available.
	
	\section*{CRediT author contribution statement}
	\textbf{Saket Adhau:} Conceptualization, Methodology, Software, Investigation, Formal analysis, Visualization, Writing -- original draft.
	\textbf{Lars Hellemo:} Methodology, Software, Supervision, Writing -- review \& editing.
	\textbf{Davide Tommasini:} Data curation, Formal analysis, Writing -- review \& editing.
	\textbf{Sigrid Aunsmo:} Data curation, Formal analysis, Writing -- review \& editing.
	\textbf{Benjamin B{\o}e Synnev{\aa}g:} Writing -- review \& editing.
	\textbf{Mari Juel:} Project administration, Funding acquisition, Writing -- review \& editing.
	\textbf{Brage Rugstad Knudsen:} Conceptualization, Supervision, Writing -- review \& editing.
	
	\section*{Funding}
	This work was supported by the Research Council of Norway through the ZEESA project (Zero Emission Energy Systems for the Arctic) [grant number 336342]. The funding source had no involvement in the study design, the collection, analysis and interpretation of data, the writing of the article or the decision to submit it for publication.
	
	\section*{Acknowledgements}
	The authors thank Store Norske Spitsbergen Kulkompani (Store Norske), a partner in the ZEESA project, for providing the metered energy data for Isfjord Radio and for technical support and valuable discussions on the site and its energy system.
	
	\section*{Declaration of interests}
	The authors declare that they have no known competing financial interests or personal relationships that could have appeared to influence the work reported in this paper.
	
	\section*{Declaration of generative AI and AI-assisted technologies in the manuscript preparation process}
	During the preparation of this work the authors used Claude (Anthropic) to improve the language and readability of the manuscript. After using this tool, the authors reviewed and edited the content as needed and take full responsibility for the content of the published article.
	
	\section*{Supplementary material}
	Supplementary material: origin of the input series (Table S1), validation of the PV model and of the hourly wind series against measurements (Tables S2 and S3), annual input statistics and designs for each weather year (Table S4), and techno-economic parameters (Table S5), and an estimate of the TES heat loss (Note S1).
	
	\bibliographystyle{elsarticle-num-names}
	\bibliography{references}
	
\end{document}